\documentclass[journal]{IEEEtran}
\usepackage{amsmath,amssymb,amsfonts}

\usepackage{amsthm}
\usepackage{cite}
\usepackage{graphicx}
\usepackage[caption=false,font=footnotesize,captionskip=2pt]{subfig}
\usepackage{url}
\makeatletter
\def\section{\@startsection{section}{1}{\z@}{1.6ex plus 0.5ex minus 0.4ex}{0.6ex plus 0.3ex minus 0.1ex}{\normalfont\normalsize\centering\scshape}}
\def\subsection{\@startsection{subsection}{2}{\z@}{1.3ex plus 0.4ex minus 0.3ex}{0.5ex plus 0.2ex minus 0.1ex}{\normalfont\normalsize\itshape}}
\makeatother

\newtheorem{assumption}{Assumption}
\newtheorem{theorem}{Theorem}
\newtheorem{lemma}{Lemma}
\newtheorem{proposition}{Proposition}
\newtheorem{remark}{Remark}

\begin{document}
\title{\fontsize{22}{26}\selectfont Data Heterogeneity Aware Pinching-Antenna Placement\\and Resource Allocation for Federated Learning}
\author{Yushen Lin,~\IEEEmembership{Member,~IEEE}\thanks{Yushen Lin is with the School of Electrical and Electronic Engineering, Nanyang Technological University, Singapore.}}
\IEEEaftertitletext{\vspace{-1.5\baselineskip}}
\maketitle

\begin{abstract}
This letter investigates data heterogeneity aware antenna placement and resource allocation for an uplink pinching-antenna assisted federated learning (FL) network with unreliable uploading. By analyzing the convergence of federated averaging (FedAvg) with the inverse-probability correction, the convergence error caused by upload outage is shown to be a sum of the outage odds of the devices, weighted by their gradient variances and data heterogeneity. Based on this, the antenna position and the bandwidth allocation are jointly optimized to minimize this convergence error. 
Simulation results demonstrate that the proposed scheme reduces the required transmit power and recovers most of the accuracy loss caused by upload outage.
\end{abstract}


\section{Introduction}
Federated learning (FL) enables distributed devices to collaboratively train a shared model without sharing raw data \cite{mcmahan2017communication}. When FL is deployed over wireless networks, the learning performance is affected by the communication conditions of the devices \cite{chen2021joint,salehi2021federated}. In particular, the local models of the devices located far from the antenna of the server can hardly be received reliably, even though their local data may be important for training. To address this issue, pinching antennas have emerged as a promising flexible-antenna technology \cite{ding2025flexible}, where an antenna can be activated along a dielectric waveguide to establish strong line-of-sight (LoS) links to nearby devices.

Existing studies on pinching antennas for FL mainly design the antenna position to reduce the training latency \cite{lin2025pinching,lin2026tail,hybrid2025straggler}, to jointly reduce the latency and the optimality gap \cite{fedpass2026}, or to minimize the age of information \cite{wang2026aoi}. In these studies, the local models are generally assumed to be received by the server, or excluded only when a deadline is missed over deterministic LoS channels \cite{lin2025pinching}. In practice, the LoS links may be blocked and are accompanied by scattering \cite{wang2026pass}, and hence, the uploading of local models may fail \cite{chen2021joint,salehi2021federated}. Although the resulting bias of the aggregation can be removed by the inverse-probability correction \cite{salehi2021federated,lin2025pinching}, an additional aggregation variance is introduced, which is particularly harmful when the local datasets are not independent and identically distributed (non-IID), since the local models are biased towards their local data distributions \cite{zhao2018federated}. Moreover, the impacts of data heterogeneity and transmission outage on wireless FL have been studied for conventional fixed-position antennas \cite{wang2022quantized}, where the large-scale path losses cannot be reconfigured. In contrast, a single pinching antenna determines the large-scale path losses of all devices simultaneously, which induces a reliability tradeoff among spatially separated devices. Motivated by this, this letter investigates data heterogeneity aware antenna placement and resource allocation for an uplink pinching-antenna assisted FL network. By analyzing the convergence of federated averaging (FedAvg) with unreliable uploading, the resulting convergence error is shown to be weighted by the gradient variance and data heterogeneity of each device. Based on this, the antenna position and the bandwidth are jointly optimized.

\section{System Model and Problem Formulation}
Consider an uplink pinching-antenna assisted FL system, where $N$ single-antenna devices upload their local models to the server through a single pinching antenna activated on a dielectric waveguide. The devices are indexed by $n\in\mathcal{N}=\{1,2,\cdots,N\}$ and located in a rectangular area of size $D_x\times D_y$ centered at the origin. The waveguide is installed parallel to the $x$-axis at height $d$ and spans the whole length $D_x$, where its feed point is at the left end, i.e., $\boldsymbol{\psi}_{\mathrm{feed}}=(-D_x/2,0,d)$.

\subsection{Pinching-Antenna Assisted Federated Learning Framework}\label{sec:fl}
In the considered network, the devices have non-IID local datasets, and device $n$ owns $\beta_n$ local training samples. The local loss function of device $n$ and the global loss function are respectively defined as follows \cite{mcmahan2017communication}:
\begin{equation}
f_n(\mathbf{w})=\frac{1}{\beta_n}\sum_{i=1}^{\beta_n}\ell(\mathbf{w};\boldsymbol{\xi}_{n,i}),
\end{equation}
and $F(\mathbf{w})=\sum_{n\in\mathcal{N}}\rho_nf_n(\mathbf{w})$, where $\mathbf{w}$ is the model parameter vector, $\ell(\mathbf{w};\boldsymbol{\xi})$ is the loss function of $\mathbf{w}$ on sample $\boldsymbol{\xi}$, $\boldsymbol{\xi}_{n,i}$ is the $i$-th sample of device $n$, and $\rho_n\triangleq\beta_n/\sum_{n'\in\mathcal{N}}\beta_{n'}$ is its aggregation weight.

Model training is performed over $T$ communication rounds. At the beginning of round $t\in\{1,2,\cdots,T\}$, the server broadcasts the global model $\mathbf{w}^{(t)}$ to all devices\footnote{In this work, only the uplink uploading phase is optimized, and the downlink broadcast is assumed to be error-free as in \cite{chen2021joint}, since the server can broadcast at much higher power over the full bandwidth.}. Each device then performs $K$ local iterations on its dataset, updating its local model as follows \cite{mcmahan2017communication}:
\begin{equation}
\mathbf{w}_{n,k+1}^{(t)}=\mathbf{w}_{n,k}^{(t)}-\alpha\nabla\ell\big(\mathbf{w}_{n,k}^{(t)};\boldsymbol{\xi}_{n,k}^{(t)}\big),
\end{equation}
where $k\in\{0,1,\cdots,K-1\}$, $\mathbf{w}_{n,0}^{(t)}=\mathbf{w}^{(t)}$, $\boldsymbol{\xi}_{n,k}^{(t)}$ is the sample randomly selected from the local dataset of device $n$, and $\alpha$ is the learning rate. After local training, all devices upload their local models $\mathbf{w}_n^{(t)}\triangleq\mathbf{w}_{n,K}^{(t)}$ to the server via the pinching antenna. Due to unreliable uploading, the local model of device $n$ may not be received, which is characterized by the reception indicator $\chi_n^{(t)}\in\{0,1\}$, where $\chi_n^{(t)}=1$ indicates successful reception in round $t$, and $q_n\triangleq\Pr\{\chi_n^{(t)}=1\}$ is the successful reception probability derived in \eqref{eq:qn}. Then, the server updates the global model based on FedAvg \cite{mcmahan2017communication} with the inverse-probability correction in \cite{salehi2021federated,lin2025pinching} as follows:
\begin{equation}
\mathbf{w}^{(t+1)}=\mathbf{w}^{(t)}+\sum_{n\in\mathcal{N}}\frac{\rho_n\chi_n^{(t)}}{q_n}\big(\mathbf{w}_n^{(t)}-\mathbf{w}^{(t)}\big),\label{eq:agg}
\end{equation}
where the scaling factor $1/q_n$ ensures $\mathbb{E}_{\chi}\big[\mathbf{w}^{(t+1)}\big]=\sum_{n\in\mathcal{N}}\rho_n\mathbf{w}_n^{(t)}$, and $\mathbb{E}_{\chi}[\cdot]$ denotes the expectation over the reception indicators.

\subsection{Pinching-Antenna Based Local Model Uploading}\label{sec:upload}
The locations of all devices and the Rician factor are assumed to be available at the server, and hence, the antenna position and the bandwidth allocation are determined before training and remain unchanged in all communication rounds. Following \cite{sun2026pinching}, Rician fading is adopted, and the channel between device $n$ and the server in round $t$ is given by
\begin{equation}
h_n^{(t)}=\frac{\eta e^{-j\theta_{\mathrm{w}}}}{\|\boldsymbol{\psi}_n-\boldsymbol{\psi}_{\mathrm{pin}}\|}\left(\sqrt{\frac{\kappa}{\kappa+1}}e^{-j\theta_n}+\sqrt{\frac{1}{\kappa+1}}g_n^{(t)}\right),\label{eq:channel}
\end{equation}
where $\theta_{\mathrm{w}}=\frac{2\pi}{\lambda_g}\|\boldsymbol{\psi}_{\mathrm{feed}}-\boldsymbol{\psi}_{\mathrm{pin}}\|$ is the in-waveguide phase shift, $\theta_n=\frac{2\pi}{\lambda}\|\boldsymbol{\psi}_n-\boldsymbol{\psi}_{\mathrm{pin}}\|$ is the free-space phase shift of the LoS component, $\eta=\frac{c}{4\pi f_c}$, $c$ is the speed of light, $f_c$ and $\lambda$ are the carrier frequency and wavelength, $\lambda_g=\frac{\lambda}{n_{\mathrm{eff}}}$ is the wavelength in the dielectric waveguide, $n_{\mathrm{eff}}$ is the effective refractive index, $\kappa$ is the Rician factor, and $g_n^{(t)}\sim\mathcal{CN}(0,1)$ is the scattered component, which remains unchanged during the uploading phase, and is independent across devices and communication rounds, and of the local training. Moreover, $\boldsymbol{\psi}_n=(x_n,y_n,0)$ and $\boldsymbol{\psi}_{\mathrm{pin}}=(x_{\mathrm{pin}},0,d)$ are the locations of device $n$ and the pinching antenna, respectively. The in-waveguide propagation loss is neglected, as this causes no significant performance degradation under mild conditions \cite{xu2025pinching}.

During the uploading phase, frequency division multiple access (FDMA) is adopted, and $h_n^{(t)}$ is assumed to be identical over all frequency bands. Each device transmits with the maximum transmit power $P_{\mathrm{max}}$, and hence, the achievable data rate of device $n$ in round $t$ is given by
\begin{equation}
R_n^{(t)}=b_n\log_2\left(1+\frac{P_{\mathrm{max}}|h_n^{(t)}|^2}{b_nN_0}\right),
\end{equation}
where $b_n$ is the bandwidth allocated to device $n$, and $N_0$ is the noise power spectral density. For device $n$, the local model uploading time is $T_{\mathrm{up},n}^{(t)}=D_{\mathrm{lm}}/R_n^{(t)}$, where $D_{\mathrm{lm}}$ is the data size of the local model in bits. Since uploading must be completed within a deadline $T_{\mathrm{max}}$ in each round, the local model of device $n$ is successfully received, i.e., $\chi_n^{(t)}=1$, if and only if $T_{\mathrm{up},n}^{(t)}\leq T_{\mathrm{max}}$, which is equivalent to $G_n^{(t)}\geq u_n$; otherwise, an upload outage occurs. Here, $G_n^{(t)}\triangleq\big|\sqrt{\kappa/(\kappa+1)}e^{-j\theta_n}+\sqrt{1/(\kappa+1)}g_n^{(t)}\big|^2$ is the normalized channel gain, and
\begin{equation}
u_n\triangleq\frac{N_0\phi(b_n)\left((x_{\mathrm{pin}}-x_n)^2+y_n^2+d^2\right)}{\eta^2P_{\mathrm{max}}},
\end{equation}
where $\phi(b_n)\triangleq b_n\big(2^{D_{\mathrm{lm}}/(T_{\mathrm{max}}b_n)}-1\big)$. Since $2(\kappa+1)G_n^{(t)}$ follows the noncentral chi-square distribution with two degrees of freedom and noncentrality parameter $2\kappa$, the successful reception probability of device $n$ can be expressed as follows:
\begin{equation}
q_n=\Pr\big\{T_{\mathrm{up},n}^{(t)}\leq T_{\mathrm{max}}\big\}=Q_1\Big(\sqrt{2\kappa},\sqrt{2(\kappa+1)u_n}\Big),\label{eq:qn}
\end{equation}
where $Q_1(\cdot,\cdot)$ is the first-order Marcum Q-function.

\subsection{Convergence Analysis under Unreliable Uploading}
In order to analyze the convergence of the considered FL algorithm under unreliable uploading, the following assumptions are considered \cite{wang2022quantized}:
\begin{assumption}\label{ass:smooth}
With respect to $\mathbf{w}$, $\nabla f_n(\mathbf{w})$ is $L$-Lipschitz continuous, i.e., $\|\nabla f_n(\mathbf{w})-\nabla f_n(\mathbf{w}')\|\leq L\|\mathbf{w}-\mathbf{w}'\|,\forall\mathbf{w},\mathbf{w}',\forall n\in\mathcal{N}$.
\end{assumption}
\begin{assumption}\label{ass:gradient_noise}
The stochastic gradient of each device is unbiased and its variance is bounded, i.e.,
\begin{align}
&\mathbb{E}\big[\nabla\ell(\mathbf{w};\boldsymbol{\xi}_n)\big]=\nabla f_n(\mathbf{w}),\nonumber\\
&\mathbb{E}\big[\|\nabla\ell(\mathbf{w};\boldsymbol{\xi}_n)-\nabla f_n(\mathbf{w})\|^2\big]\leq\sigma_n^2,\forall\mathbf{w},
\end{align}
where $\sigma_n^2$ bounds the gradient noise variance, and $\boldsymbol{\xi}_n$ is randomly sampled from device $n$'s dataset, independently across devices, local iterations and communication rounds.
\end{assumption}
\begin{assumption}\label{ass:heterogeneity}
The gradient divergence between $f_n(\cdot)$ and $F(\cdot)$ is bounded, i.e., $\|\nabla f_n(\mathbf{w})-\nabla F(\mathbf{w})\|^2\leq\zeta_n^2,\forall\mathbf{w}$, where $\zeta_n$ characterizes the data heterogeneity of device $n$.
\end{assumption}
These assumptions yield the following theorem.
\begin{theorem}\label{thm:conv}
If $\alpha\leq1/(8LK)$ and $\sum_{n\in\mathcal{N}}\rho_n^2\left(\frac{1}{q_n}-1\right)\leq\frac{1}{20L\alpha K}$, the average expected squared gradient norm of the global loss over $T$ rounds satisfies
\begin{align}
&\frac{1}{T}\sum_{t=1}^{T}\mathbb{E}\big[\|\nabla F(\mathbf{w}^{(t)})\|^2\big]\leq\frac{4\big(F(\mathbf{w}^{(1)})-F^{*}\big)}{\alpha KT}\nonumber\\
&\quad+4L\alpha\sum_{n\in\mathcal{N}}\rho_n^2\sigma_n^2+4L^2\alpha^2K\sum_{n\in\mathcal{N}}\rho_n(\sigma_n^2+3K\zeta_n^2)\nonumber\\
&\quad+4L\alpha\sum_{n\in\mathcal{N}}\omega_n\left(\frac{1}{q_n}-1\right),\label{eq:bound}
\end{align}
where $\omega_n\triangleq\rho_n^2\big(\sigma_n^2+3K\zeta_n^2\big)$ and $F^{*}\triangleq\inf_{\mathbf{w}}F(\mathbf{w})>-\infty$.
\end{theorem}
\begin{IEEEproof}
Refer to the Appendix.
\end{IEEEproof}

It is indicated by Theorem~\ref{thm:conv} that the last term in \eqref{eq:bound} vanishes when $q_n=1,\forall n\in\mathcal{N}$, i.e., it represents the contribution of unreliable uploading to the convergence bound. Based on Theorem~\ref{thm:conv}, the following remark can be obtained.
\begin{remark}
For given $\rho_n$ and $\sigma_n$, $\omega_n$ increases with $\zeta_n$, i.e., the failed reception of the local model of a device with more heterogeneous data leads to a larger convergence error bound, and this effect is amplified by $K$. For the homogeneous case, i.e., $\zeta_n=0,\forall n\in\mathcal{N}$, which holds for ideal IID data, $\omega_n$ reduces to $\rho_n^2\sigma_n^2$, i.e., data heterogeneity no longer affects antenna placement. In practice, $\sigma_n^2$ and $\zeta_n^2$ can be estimated from the local stochastic gradients.
\end{remark}

\subsection{Problem Formulation}\label{sec:prob}
Based on Theorem~\ref{thm:conv}, the antenna position and the bandwidth of all devices are jointly considered to minimize the convergence error caused by unreliable uploading, where the constant $4L\alpha$ in \eqref{eq:bound} is omitted. Accordingly, the convergence error minimization problem is formulated as follows:
\begin{subequations}\label{P1}
\begin{align}
\min_{x_{\mathrm{pin}},\mathbf{b}}\quad&\sum\nolimits_{n\in\mathcal{N}}\omega_n\left(\frac{1}{q_n}-1\right)\label{P1a}\\
\mathrm{s.t.}\quad&x_{\mathrm{pin}}\in\left[-\frac{D_x}{2},\frac{D_x}{2}\right],\label{P1b}\\
&\sum\nolimits_{n\in\mathcal{N}}b_n\leq B,\label{P1c}\\
&b_n>0,\forall n\in\mathcal{N},\label{P1d}\\
&\sum\nolimits_{n\in\mathcal{N}}\rho_n^2\left(\frac{1}{q_n}-1\right)\leq\Theta_{\mathrm{max}},\label{P1e}
\end{align}
\end{subequations}
where $\mathbf{b}\triangleq[b_1,\cdots,b_N]^T$ is the vector of bandwidth allocations to all devices. In problem \eqref{P1}, constraint \eqref{P1b} specifies the feasible antenna position, and constraints \eqref{P1c} and \eqref{P1d} indicate that the total bandwidth cannot exceed $B$ and the bandwidth of each device is positive, respectively. Constraint \eqref{P1e} limits the amplification of the received local model updates in \eqref{eq:agg} with the threshold $\Theta_{\mathrm{max}}$, which implies $q_n\geq\rho_n^2/(\rho_n^2+\Theta_{\mathrm{max}})$, and hence, avoids the instability of the inverse-probability correction when $q_n$ is small \cite{wang2022quantized}. Moreover, the conditions of Theorem~\ref{thm:conv} are satisfied if $\alpha\leq\min\{1/(8LK),1/(20LK\Theta_{\mathrm{max}})\}$, which can be ensured when an upper bound of $L$ is available; otherwise, $\Theta_{\mathrm{max}}$ is treated as a tunable design parameter.

Note that $1/q_n-1=(1-q_n)/q_n$ is the outage odds of device $n$, and the antenna position affects the successful reception probabilities of all devices simultaneously, while the bandwidth of each device only affects its own. Problem \eqref{P1} is generally not jointly convex due to the product of $\phi(b_n)$ and $(x_{\mathrm{pin}}-x_n)^2+y_n^2+d^2$ in $u_n$. Nevertheless, since the survival function of $G_n^{(t)}$ is log-concave \cite{finner1997log}, $1/q_n$ is convex and increasing in $u_n$, where $u_n$ is convex in $x_{\mathrm{pin}}$ and, since $\phi(\cdot)$ is convex, also convex in $b_n$. Hence, problem \eqref{P1} is convex with respect to $x_{\mathrm{pin}}$ for given $\mathbf{b}$, and convex with respect to $\mathbf{b}$ for given $x_{\mathrm{pin}}$, which will be exploited in Section~\ref{sec:solution}.

\section{Joint Antenna Placement and Bandwidth Allocation}\label{sec:solution}
\subsection{Optimal Bandwidth Allocation}
For notational simplicity, define $\nu_n\triangleq N_0\big((x_{\mathrm{pin}}-x_n)^2+y_n^2+d^2\big)/(\eta^2P_{\mathrm{max}})$, i.e., $u_n=\nu_n\phi(b_n)$, and
\begin{equation}
\Upsilon(u)\triangleq\frac{1}{Q_1\big(\sqrt{2\kappa},\sqrt{2(\kappa+1)u}\big)}-1,\label{eq:Upsilon}
\end{equation}
i.e., $1/q_n-1=\Upsilon(u_n)$. As discussed in Section~\ref{sec:prob}, $\Upsilon(\cdot)$ is convex and increasing, and its derivative is given by $\Upsilon'(u)=f_G(u)/Q_1^2\big(\sqrt{2\kappa},\sqrt{2(\kappa+1)u}\big)$, where $f_G(u)=(\kappa+1)e^{-\kappa-(\kappa+1)u}I_0\big(2\sqrt{\kappa(\kappa+1)u}\big)$ is the probability density function of $G_n^{(t)}$, and $I_0(\cdot)$ is the zeroth-order modified Bessel function of the first kind. For a given $x_{\mathrm{pin}}$, problem \eqref{P1} reduces to the following bandwidth allocation problem:
\begin{subequations}\label{P2}
\begin{align}
\min_{\mathbf{b}}\quad&\sum\nolimits_{n\in\mathcal{N}}\omega_n\Upsilon\big(\nu_n\phi(b_n)\big)\label{P2a}\\
\mathrm{s.t.}\quad&\eqref{P1c},\ \eqref{P1d},\ \eqref{P1e},\label{P2b}
\end{align}
\end{subequations}
which is convex and satisfies Slater's condition if it is strictly feasible. Hence, by using the Karush-Kuhn-Tucker (KKT) conditions, the following lemma can be obtained.
\begin{lemma}\label{lem:bw}
If problem \eqref{P2} is strictly feasible, its optimal solution is given by the unique $b_n^*$ that satisfies
\begin{equation}
(\omega_n+\mu\rho_n^2)\nu_n\big|\phi'(b_n^*)\big|\Upsilon'\big(\nu_n\phi(b_n^*)\big)=\tau,\forall n\in\mathcal{N},\label{eq:kkt_b}
\end{equation}
where $\tau>0$ and $\mu\geq0$ are the Lagrange multipliers associated with \eqref{P1c} and \eqref{P1e}, respectively. The multiplier $\tau$ is chosen such that $\sum_{n\in\mathcal{N}}b_n^*=B$. The multiplier $\mu$ is zero when the solution computed with $\mu=0$ satisfies \eqref{P1e}. Otherwise, $\mu>0$ is chosen to satisfy $\sum_{n\in\mathcal{N}}\rho_n^2\Upsilon(\nu_n\phi(b_n^*))=\Theta_{\mathrm{max}}$.
\end{lemma}
\begin{IEEEproof}
Since $\Upsilon(\nu_n\phi(b_n))$ is decreasing and strictly convex in $b_n$, constraint \eqref{P1c} is active at the optimum, and the left-hand side of \eqref{eq:kkt_b} strictly decreases from infinity to zero as $b_n$ increases. Hence, \eqref{eq:kkt_b} has a unique solution for any $\tau>0$, and $\tau$ can be obtained by a bisection search based on $\sum_{n\in\mathcal{N}}b_n^*=B$. Moreover, the left-hand side of \eqref{P1e} at the solution is continuous and non-increasing in $\mu$, and hence, $\mu$ can also be obtained by a bisection search.
\end{IEEEproof}

Lemma~\ref{lem:bw} shows that the optimal allocation equalizes the decrease in weighted outage odds per unit bandwidth across devices. Since the left-hand side of \eqref{eq:kkt_b} increases with both $\omega_n$ and $\nu_n$, more bandwidth is allocated to the devices with more heterogeneous data, and to those farther from the antenna.

\subsection{Optimal Antenna Placement}
Since moving the pinching antenna towards $[x_{\mathrm{min}},x_{\mathrm{max}}]$ decreases $\nu_n$ of all devices, where $x_{\mathrm{min}}\triangleq\min_{n\in\mathcal{N}}x_n$ and $x_{\mathrm{max}}\triangleq\max_{n\in\mathcal{N}}x_n$, the optimal antenna position satisfies $x_{\mathrm{pin}}^*\in[x_{\mathrm{min}},x_{\mathrm{max}}]$. The following proposition holds.
\begin{proposition}\label{prop:pos}
The optimal solution of problem \eqref{P1} satisfies
\begin{equation}
x_{\mathrm{pin}}^*=\frac{\sum_{n\in\mathcal{N}}\gamma_nx_n}{\sum_{n\in\mathcal{N}}\gamma_n},\ \ \gamma_n\triangleq\frac{\phi(b_n^*)}{\big|\phi'(b_n^*)\big|\nu_n^*},\label{eq:balance}
\end{equation}
where $\nu_n^*$ denotes $\nu_n$ at $x_{\mathrm{pin}}^*$.
\end{proposition}
\begin{IEEEproof}
With $u_n^*\triangleq\nu_n^*\phi(b_n^*)$, the stationarity condition of the Lagrangian of \eqref{P1} with respect to $x_{\mathrm{pin}}$ is $\sum_{n\in\mathcal{N}}(\omega_n+\mu\rho_n^2)\Upsilon'(u_n^*)\phi(b_n^*)(x_{\mathrm{pin}}^*-x_n)=0$, where $\mu$ is the multiplier in Lemma~\ref{lem:bw}. Substituting \eqref{eq:kkt_b} proves the result.
\end{IEEEproof}

It is indicated by Proposition~\ref{prop:pos} that the optimal antenna position is a weighted average of the device locations along the waveguide, where the weight $\gamma_n$ does not explicitly depend on $\omega_n$ or $\kappa$, i.e., the data heterogeneity and the Rician factor affect the antenna position only through the bandwidth allocation. Since $\phi(b_n)$ is log-convex, $\phi(b_n)/|\phi'(b_n)|$ increases with $b_n$, and hence, combined with Lemma~\ref{lem:bw}, a device with more heterogeneous data is allocated more bandwidth, which in turn moves the pinching antenna towards it.

\begin{figure*}[!t]
\centering
\subfloat[]{\includegraphics[width=0.295\textwidth]{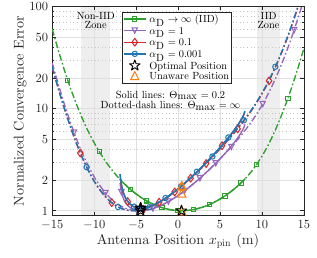}\label{fig:position}}\hfill
\subfloat[]{\includegraphics[width=0.195\textwidth]{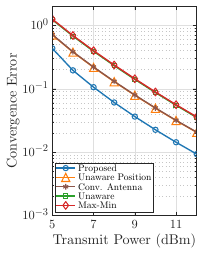}\label{fig:power}}\hfill
\subfloat[]{\includegraphics[width=0.195\textwidth]{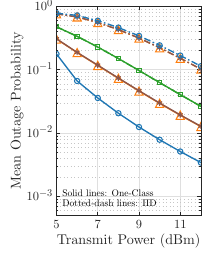}\label{fig:outage}}\hfill
\subfloat[]{\includegraphics[width=0.295\textwidth]{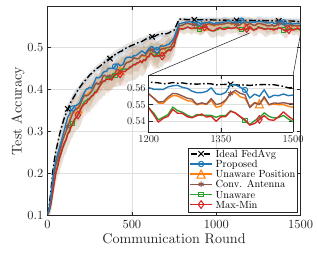}\label{fig:learning}}
\caption{Simulation results. (a) Impact of the antenna position on the convergence error. (b) Impact of the transmit power on the convergence error. (c) Impact of the transmit power on the outage probability. (d) Test accuracy versus the communication round.}
\label{fig:sim}
\end{figure*}

\subsection{Algorithm and Complexity}
Since problem \eqref{P2} is optimally solved by Lemma~\ref{lem:bw} for any given $x_{\mathrm{pin}}$, problem \eqref{P1} is solved by a one-dimensional search over $[x_{\mathrm{min}},x_{\mathrm{max}}]$, which is required since \eqref{eq:balance} can be satisfied by multiple antenna positions, e.g., when the devices are located in two separated clusters. A candidate is discarded if problem \eqref{P2} is infeasible, i.e., if \eqref{P1e} is violated at the solution of \eqref{eq:kkt_b} with $\omega_n$ and $\mu$ replaced by $\rho_n^2$ and $0$, respectively. Since $\mu$ and $\tau$ are obtained by nested bisection searches, the complexity of the proposed algorithm is $\mathcal{O}(IC_{\mu}C_{\tau}C_bN)$, where $I$ denotes the number of candidates, and $C_{\mu}$, $C_{\tau}$ and $C_b$ denote the numbers of iterations of the bisection searches for $\mu$, $\tau$ and $b_n$, respectively.

\section{Simulation Results}\label{sec:sim}
In this section, simulation results are presented to evaluate the performance of the proposed scheme. Since the local data of a device generally depends on its location \cite{wang2022quantized}, the devices are located in two clusters centered at $x=10$~m and $x=-10$~m, where devices 1--5 in the former have IID data, and devices 6--10 in the latter have non-IID data. In each cluster, $x_n$ is uniformly distributed within 3~m of the center, and $y_n$ is uniformly distributed in $[-D_y/2,D_y/2]$. Each device has $\beta_n=3000$ CIFAR-10 samples, which are drawn uniformly for devices 1--5, and by the Dirichlet distribution with parameter $\alpha_{\mathrm{D}}=0.001$ for devices 6--10, i.e., almost a single class per device. The simulation parameters are set as follows: $D_x=40$~m, $D_y=10$~m, $d=3$~m, $f_c=28$~GHz, $B=400$~MHz, $N_0=-167$~dBm/Hz, $\kappa=5$, $P_{\mathrm{max}}=5$~dBm, $T_{\mathrm{max}}=11$~ms, and $\Theta_{\mathrm{max}}=0.2$. A LeNet-5 network is trained with $D_{\mathrm{lm}}=1.984$~Mbit, $K=5$, $T=1500$, a mini-batch size of 128, and $\alpha=0.05$, which is reduced to $0.01$ after $T/2$ rounds, where $\omega_n$ is estimated at $\mathbf{w}^{(1)}$. For comparison, the following benchmarks are considered: 1) \emph{Unaware}, where $\omega_n$ is replaced by $\rho_n^2$ in problem \eqref{P1}; 2) \emph{Unaware Position} and 3) \emph{Conv. Antenna}, where the antenna is placed at the position of Unaware and at $(0,0,d)$, respectively, and the bandwidth is allocated by Lemma~\ref{lem:bw}; and 4) \emph{Max-Min}, where the minimum successful reception probability is maximized. The results are averaged over 49 feasible random realizations.

In Fig.~\ref{fig:sim}\subref{fig:position}, the impact of the antenna position on the convergence error is investigated for one realization, where each curve is normalized by its minimum without \eqref{P1e}. As can be observed, for IID data, the optimal antenna position almost coincides with that of Unaware, whereas for non-IID data, the antenna is moved by about 4.9~m towards devices 6--10. This is because the total $\omega_n$ of devices 6--10 is 16--30 times that of devices 1--5, and hence, more bandwidth is allocated to them, which attracts the antenna as indicated by Proposition~\ref{prop:pos}.

Figs.~\ref{fig:sim}\subref{fig:power} and \ref{fig:sim}\subref{fig:outage} show the impact of the transmit power on the convergence error and the mean outage probability. It can be observed that the proposed scheme achieves the smallest convergence error for all transmit powers. In particular, at $P_{\mathrm{max}}=5$~dBm, the convergence error is reduced by 64.7\% and 38.7\% compared with Unaware and Unaware Position, which require 1.90~dB and 0.86~dB more transmit power to achieve the same convergence error, respectively. Moreover, the mean outage probability of devices 6--10 is reduced from 0.48 for Unaware to 0.18 at the cost of that of devices 1--5, whereas the average number of successfully received local models per round is almost unchanged, i.e., 5.20 versus 5.24. It is worth noting that the gain of antenna placement relies on the spatial correlation of data heterogeneity, i.e., if the devices are randomly assigned to the two clusters, the additional transmit power required by Unaware Position decreases to 0.11~dB, whereas that required by Unaware is still 1.09~dB.

In Fig.~\ref{fig:sim}\subref{fig:learning}, the test accuracy of the considered schemes is presented, where Ideal FedAvg denotes $q_n=1,\forall n\in\mathcal{N}$, and the shaded areas denote one standard deviation over 12 realizations. As can be observed, the proposed scheme recovers about 80\% of the accuracy loss of Unaware caused by upload outage, i.e., the final accuracy loss compared with Ideal FedAvg is reduced from 1.9 to 0.4 percentage points, and requires 18\% fewer rounds to reach 80\% of the final accuracy of Ideal FedAvg. Moreover, the ranking of the schemes is consistent with that in Fig.~\ref{fig:sim}\subref{fig:power}, which verifies the effectiveness of the convergence error in \eqref{P1a} as a design metric.

\section{Conclusions}
In this letter, data heterogeneity aware antenna placement and bandwidth allocation have been investigated for a pinching-antenna assisted FL network with unreliable uploading, where the optimal bandwidth allocation and antenna position were obtained to minimize the convergence error caused by upload outage. Simulation results showed that the proposed scheme outperforms the heterogeneity-unaware benchmarks in terms of the convergence error and the test accuracy, where the gain of antenna placement relies on the spatial correlation of data heterogeneity.

\appendix[Proof of Theorem~\ref{thm:conv}]
For notational simplicity, define $\boldsymbol{\Delta}_n^{(t)}\triangleq\mathbf{w}_n^{(t)}-\mathbf{w}^{(t)}$ and $\bar{\boldsymbol{\Delta}}^{(t)}\triangleq\sum_{n\in\mathcal{N}}\rho_n\boldsymbol{\Delta}_n^{(t)}$, and let $\mathbb{E}_t[\cdot]$ denote the expectation conditioned on $\mathbf{w}^{(t)}$. Since $\chi_n^{(t)}$ only depends on the scattered component, $\{\chi_n^{(t)}\}_{n\in\mathcal{N}}$ are independent across devices and independent of the local models, with $\mathbb{E}[\chi_n^{(t)}]=q_n$. Hence, $\mathbb{E}_{\chi}[\mathbf{w}^{(t+1)}-\mathbf{w}^{(t)}]=\bar{\boldsymbol{\Delta}}^{(t)}$, and similar to \cite{lin2025pinching}, we obtain
\begin{align}
\mathbb{E}_{\chi}\big[\|\mathbf{w}^{(t+1)}-\mathbf{w}^{(t)}\|^2\big]=&\ \|\bar{\boldsymbol{\Delta}}^{(t)}\|^2\nonumber\\
&+\sum_{n\in\mathcal{N}}\rho_n^2\Big(\frac{1}{q_n}-1\Big)\|\boldsymbol{\Delta}_n^{(t)}\|^2.
\end{align}
Since $F(\cdot)$ is $L$-smooth by Assumption~\ref{ass:smooth},
\begin{align}
\mathbb{E}_t\big[F(\mathbf{w}^{(t+1)})\big]\leq&\ F(\mathbf{w}^{(t)})+\mathbb{E}_t\big[\langle\nabla F(\mathbf{w}^{(t)}),\bar{\boldsymbol{\Delta}}^{(t)}\rangle\big]\nonumber\\
&+\frac{L}{2}\mathbb{E}_t\big[\|\bar{\boldsymbol{\Delta}}^{(t)}\|^2\big]\nonumber\\
&+\frac{L}{2}\sum_{n\in\mathcal{N}}\rho_n^2\Big(\frac{1}{q_n}-1\Big)\mathbb{E}_t\big[\|\boldsymbol{\Delta}_n^{(t)}\|^2\big].\label{eq:A_smooth}
\end{align}
Let $\boldsymbol{\epsilon}_{n,k}^{(t)}\triangleq\nabla\ell(\mathbf{w}_{n,k}^{(t)};\boldsymbol{\xi}_{n,k}^{(t)})-\nabla f_n(\mathbf{w}_{n,k}^{(t)})$ denote the gradient noise, which forms a martingale difference sequence over the local iterations and is independent across devices by Assumption~\ref{ass:gradient_noise}. Then, $\bar{\boldsymbol{\Delta}}^{(t)}=-\alpha(\mathbf{h}+\mathbf{z})$, where $\mathbf{h}\triangleq\sum_{k=0}^{K-1}\sum_{n\in\mathcal{N}}\rho_n\nabla f_n(\mathbf{w}_{n,k}^{(t)})$ and $\mathbf{z}\triangleq\sum_{k=0}^{K-1}\sum_{n\in\mathcal{N}}\rho_n\boldsymbol{\epsilon}_{n,k}^{(t)}$ satisfy $\mathbb{E}_t[\langle\nabla F(\mathbf{w}^{(t)}),\mathbf{z}\rangle]=0$ and $\mathbb{E}_t[\|\mathbf{z}\|^2]\leq K\sum_{n\in\mathcal{N}}\rho_n^2\sigma_n^2$. By using $-\langle\mathbf{a},\mathbf{h}\rangle=-\frac{K}{2}\|\mathbf{a}\|^2-\frac{1}{2K}\|\mathbf{h}\|^2+\frac{1}{2K}\|\mathbf{h}-K\mathbf{a}\|^2$ with $\mathbf{a}=\nabla F(\mathbf{w}^{(t)})$, $\|\mathbf{h}+\mathbf{z}\|^2\leq2\|\mathbf{h}\|^2+2\|\mathbf{z}\|^2$, Jensen's inequality, Assumption~\ref{ass:smooth}, and $\alpha\leq1/(2LK)$, the second and third terms in \eqref{eq:A_smooth} satisfy
\begin{align}
&\mathbb{E}_t\big[\langle\nabla F(\mathbf{w}^{(t)}),\bar{\boldsymbol{\Delta}}^{(t)}\rangle\big]+\frac{L}{2}\mathbb{E}_t\big[\|\bar{\boldsymbol{\Delta}}^{(t)}\|^2\big]\nonumber\\
&\leq-\frac{\alpha K}{2}\|\nabla F(\mathbf{w}^{(t)})\|^2+L\alpha^2K\sum_{n\in\mathcal{N}}\rho_n^2\sigma_n^2\nonumber\\
&\quad+\frac{\alpha L^2}{2}\sum_{k=0}^{K-1}\sum_{n\in\mathcal{N}}\rho_n\mathbb{E}_t\big[\|\mathbf{w}_{n,k}^{(t)}-\mathbf{w}^{(t)}\|^2\big].\label{eq:A_full}
\end{align}
Moreover, let $M_n\triangleq\max_{0\leq k\leq K}\mathbb{E}_t[\|\mathbf{w}_{n,k}^{(t)}-\mathbf{w}^{(t)}\|^2]$. For any $k\in\{0,1,\cdots,K\}$, the martingale property of $\boldsymbol{\epsilon}_{n,k}^{(t)}$, the Cauchy--Schwarz inequality, and Assumptions~\ref{ass:smooth}--\ref{ass:heterogeneity} yield
\begin{align}
&\mathbb{E}_t\big[\|\mathbf{w}_{n,k}^{(t)}-\mathbf{w}^{(t)}\|^2\big]\nonumber\\
&\leq2\alpha^2K\sigma_n^2+2\alpha^2K\sum_{j=0}^{k-1}\mathbb{E}_t\big[\|\nabla f_n(\mathbf{w}_{n,j}^{(t)})\|^2\big]\nonumber\\
&\leq2\alpha^2K\sigma_n^2+6\alpha^2K^2\big(L^2M_n+\zeta_n^2+\|\nabla F(\mathbf{w}^{(t)})\|^2\big).
\end{align}
Since $6\alpha^2L^2K^2\leq3/32$ for $\alpha\leq1/(8LK)$, it follows that
\begin{equation}
M_n\leq\frac{64}{29}\alpha^2K\sigma_n^2+\frac{192}{29}\alpha^2K^2\big(\zeta_n^2+\|\nabla F(\mathbf{w}^{(t)})\|^2\big),\label{eq:A_drift}
\end{equation}
and $\mathbb{E}_t[\|\boldsymbol{\Delta}_n^{(t)}\|^2]\leq M_n$. By substituting \eqref{eq:A_full} and \eqref{eq:A_drift} into \eqref{eq:A_smooth}, and defining $\Theta\triangleq\sum_{n\in\mathcal{N}}\rho_n^2(1/q_n-1)$, the following inequality can be obtained:
\begin{align}
&\mathbb{E}_t\big[F(\mathbf{w}^{(t+1)})\big]\leq F(\mathbf{w}^{(t)})+L\alpha^2K\sum_{n\in\mathcal{N}}\rho_n^2\sigma_n^2\nonumber\\
&\quad-\alpha K\Big(\frac{1}{2}-\frac{96}{29}\alpha^2L^2K^2-\frac{96}{29}L\alpha K\Theta\Big)\|\nabla F(\mathbf{w}^{(t)})\|^2\nonumber\\
&\quad+\frac{32}{29}L^2\alpha^3K^2\sum_{n\in\mathcal{N}}\rho_n\big(\sigma_n^2+3K\zeta_n^2\big)\nonumber\\
&\quad+\frac{32}{29}L\alpha^2K\sum_{n\in\mathcal{N}}\omega_n\Big(\frac{1}{q_n}-1\Big).
\end{align}
Since $\alpha\leq1/(8LK)$ and $\Theta\leq1/(20L\alpha K)$, the coefficient in parentheses is no less than $\frac{1}{2}-\frac{3}{58}-\frac{24}{145}=\frac{41}{145}>\frac{8}{29}$. By taking the total expectation, summing over $t=1,2,\cdots,T$, using $F(\mathbf{w}^{(T+1)})\geq F^{*}$, dividing both sides by $8\alpha KT/29$, and using $29/8<4$, we obtain \eqref{eq:bound}, completing the proof.

\bibliographystyle{IEEEtran}
\bibliography{IEEEabrv,refs_cited}
\end{document}